\documentclass[conference,9pt]{IEEEtran}
\IEEEoverridecommandlockouts

\usepackage{cite}
\usepackage{array}
\usepackage{amsmath,amssymb,amsfonts}
\usepackage{graphicx}
\usepackage{algorithm}
\usepackage{algpseudocode}
\usepackage{textcomp}
\usepackage{xcolor}
\usepackage{colortbl}
\usepackage{arydshln}
\usepackage{tabularx}
\usepackage{booktabs}
\usepackage{multirow}
\usepackage{threeparttable}
\usepackage{siunitx}
\usepackage{xurl}
\usepackage{makecell}
\usepackage[hidelinks]{hyperref}

\newif\ifanonymous
\anonymousfalse     

\ifanonymous
    \author{\IEEEauthorblockN{}}
\else
    \author{\normalsize
    Shaowei Gu\textsuperscript{*1,2,3} \enspace
    Qinyan Zhang\textsuperscript{*4} \enspace
    Xuerui Qiu\textsuperscript{1,2,3} \enspace
    Jiabo Tong\textsuperscript{1,2,3} \enspace
    Anjie Hu\textsuperscript{3,5} \enspace 
    Yu Shi\textsuperscript{3} \enspace \\
    Yuanhe Tian \textsuperscript{3} \enspace 
    Mingqiang Huang\textsuperscript{6} \enspace
    Guoqi Li\textsuperscript{1$\dagger$}\\
    $^1$ Institute of Automation, Chinese Academy of Sciences\\
    $^2$ School of Future Technology, University of Chinese Academy of Sciences, \quad
    $^3$ Zhongguancun Academy\\
    $^4$ School of Integrated Circuits, Huazhong University of Science and Technology, \quad
    $^5$ Beihang University\\
    $^6$ School of Artificial Intelligence, Wuhan University 
    \thanks{* Equal contribution. $\dagger$ Corresponding author: guoqi.li@ia.ac.cn.}
}
\fi

\AddToHookNext{shipout/foreground}{\put(0.5\paperwidth,-0.45in){\makebox[0pt]{\parbox{0.8\paperwidth}{\centering\footnotesize This work has been submitted to the IEEE for possible publication. Copyright may be transferred without notice, after which this version may no longer be accessible.}}}}

\begin{document}
\bstctlcite{BSTcontrol} 

\title{BASIL: Breaking the Autoregressive Bandwidth Limit with Co-Designed Speculative Inference on Edge FPGAs}

\maketitle

\begin{abstract}

Large language models (LLMs) generate tokens autoregressively, making repeated weight reads from off-chip memory a bottleneck for decoding throughput on edge FPGAs. Speculative decoding can ease this bottleneck through parallel verification of candidate tokens, but autoregressive drafting still requires a separate forward pass for each candidate. We present BASIL (\underline{B}andwidth-\underline{A}ware \underline{S}peculative \underline{I}nference for \underline{L}LMs), which unifies prefill, DFlash-based parallel drafting, and target verification on shared token processing engines. By matching the speculative block size to on-chip token parallelism, BASIL reads each model's weights from DDR once per block. Deployment-aligned draft training further increases average acceptance length. At a peak DDR bandwidth of $19.2$~GB/s, BASIL achieves end-to-end decoding throughputs of $29.4$~tokens/s on KV260 and $40.1$~tokens/s on ZCU102 for Qwen3-4B, reaching up to $4.33\times$ the weight-only autoregressive throughput bound.

\end{abstract}

\begin{IEEEkeywords}
LLM, speculative decoding, edge FPGAs, co-design.
\end{IEEEkeywords}

\section{Introduction}
\label{intro}

\begin{figure}[t]
    \centering
    \includegraphics[width=0.95\linewidth]{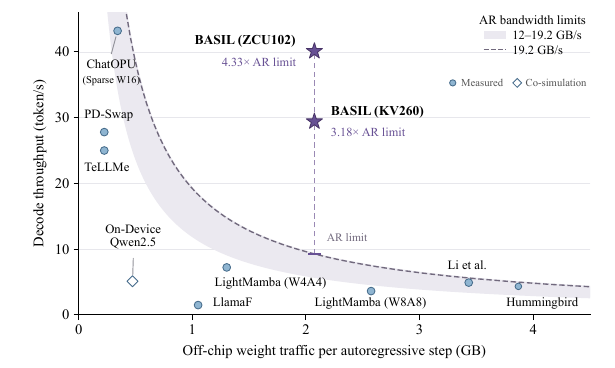}
    \caption{Decoding throughput of BASIL and representative FPGA accelerators~\cite{zhao2024chatopu}~\cite{Zhang2026PDSwap}~\cite{qiao2025tellme}~\cite{xiang2025ondeviceqwen25}~\cite{xu2024llamaf}~\cite{Wei2025LightMamba}~\cite{Li2025pushing}~\cite{li2025hummingbird}. The shaded band shows the autoregressive (AR) throughput bounds imposed by weight reads at peak bandwidths of $12$--$19.2$~GB/s.}
    \label{fig:fig1_bandwidth}
\end{figure}

In autoregressive decoding, large language models (LLMs) generate one token per forward pass. On edge FPGAs, model weights are typically stored in off-chip DDR memory, so generating each new token requires reading them again. Aggressive weight compression can reduce this traffic~\cite{qiao2025tellme}, while optimized memory access scheduling can bring decoding throughput close to the bandwidth limit imposed by weight reads~\cite{Li2025pushing}~\cite{li2025hummingbird}. However, the throughput still remains bounded by the ratio of peak memory bandwidth to off-chip weight traffic per autoregressive step. The dashed curve in Fig.~\ref{fig:fig1_bandwidth} marks this autoregressive bandwidth limit at a peak DDR bandwidth of $19.2$~GB/s. All autoregressive baselines lie below this bound.

Speculative decoding offers a way to advance generation by several tokens in a single forward pass of the target model. A smaller draft model first proposes a sequence of candidate tokens. The target model then verifies the candidates in parallel, reusing its weights across these candidates. When several consecutive candidates are accepted, the cost of reading the target weights is amortized over multiple output tokens~\cite{leviathan2023speculative}. Existing FPGA designs have explored parallel verification to improve decoding throughput, but their draft models still generate candidates autoregressively~\cite{Zhong2025specmamba}~\cite{tombesi2026spectra}. Each new candidate therefore requires a separate forward pass through the draft model and another read of the draft weights.

DFlash~\cite{chen2026dflash} builds on block diffusion~\cite{nie2025llada} to predict multiple candidate tokens in a single forward pass. By processing candidate positions in parallel, the draft model can reuse its weights across candidates, just as the target model does during verification. Prefill already exploits this form of weight reuse because the full prompt is available and the model processes multiple input tokens together. The same compute resources that support parallel execution for prefill could therefore also be used for parallel drafting and target verification during generation.

However, the actual throughput gains depend on the size of the speculative block and its cost. A larger block allows the draft to propose more candidates, but once a candidate is rejected, all later tokens in the block are discarded. The draft and target models process these additional tokens before the accepted prefix is known, and the execution cost depends on how many tokens the hardware can process in parallel. Selecting the block size therefore requires balancing gains in average acceptance length against
increases in execution latency~\cite{liu2026boosting}. This tradeoff raises a central design challenge for edge FPGAs with limited on-chip resources and DDR bandwidth: \emph{How should we choose the speculative block size and organize parallel execution for drafting and verification to translate weight reuse across tokens into higher decoding throughput?}

We present \textbf{BASIL} (\underline{B}andwidth-\underline{A}ware \underline{S}peculative \underline{I}nference for \underline{L}LMs), an algorithm-hardware co-designed system that extends weight reuse from prefill to parallel drafting and target verification. BASIL executes all three stages on multiple token processing engines (TPEs). Each TPE processes a different token in parallel, while weights and KV cache read from DDR are broadcast to all TPEs. We match the speculative block size to the number of TPEs so that the draft and target models read their own weights from DDR once per block. We further select the activation precision based on hardware cost and model quality, then train the draft model on trajectories and conditioning features from the quantized target to improve acceptance length. We evaluate end-to-end performance with Qwen3-4B~\cite{qwen3technicalreport} on KV260 and ZCU102 and provide an anonymous repository with inference demos and deployment files.\footnote{\url{https://anonymous.4open.science/r/BASIL_demo-9C9A}} Our contributions are summarized as follows:

\begin{itemize}
    
    \item \textbf{A unified architecture for speculative inference.}
    We design a unified architecture for prefill, parallel drafting, and verification on multiple TPEs with weight and KV broadcasts. The architecture supports causal and bidirectional attention, shares arithmetic units across operators to control resource cost, and overlaps matrix computation with nonlinear processing for better execution efficiency.

    \item \textbf{Hardware-guided speculative decoding.}
    We select the speculative block size by balancing gains in average acceptance length against additional off-chip traffic. We further improve average acceptance length through deployment-aligned draft training.

    \item \textbf{End-to-end evaluation on edge FPGAs.}
     At a peak DDR bandwidth of $19.2$~GB/s, BASIL achieves overall prefill and decoding throughputs of $60.4$ and $29.4$~tokens/s on KV260 and $113.3$ and $40.1$~tokens/s on ZCU102. Decoding throughput reaches up to $4.33\times$ the weight-only autoregressive throughput bound.
\end{itemize}

\section{Background and Related Works}
\label{background}

\subsection{Parallel Speculative Decoding}
\label{subsec:SD}

Speculative decoding~\cite{leviathan2023speculative} accelerates LLM inference by using a lightweight \textit{draft model} to propose candidate tokens for parallel verification by a larger \textit{target model}, while preserving the target model's output distribution. However, earlier methods such as EAGLE~\cite{li2025eagle3} still rely on autoregressive drafting, where sequential dependencies across drafting steps limit parallelism. DFlash~\cite{chen2026dflash} uses block diffusion~\cite{nie2025llada} to predict all candidate tokens within a block in a single forward pass, extending token parallelism from target verification to candidate generation in the draft model.

\begin{figure}[t]
    \centering
    \includegraphics[width=0.98\linewidth]{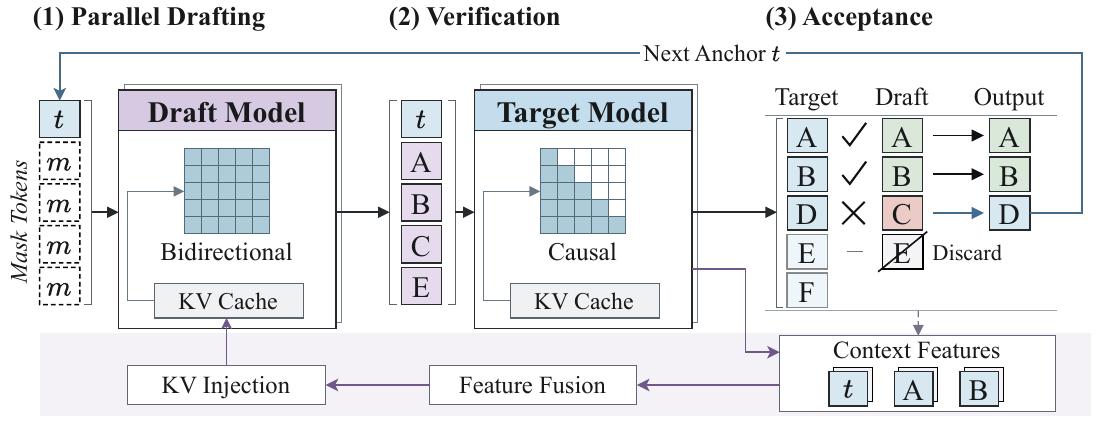}
    \caption{DFlash speculative decoding with block diffusion drafting.}
    \label{fig:dflash}
\end{figure}

DFlash constructs each draft input from a target-generated anchor token $t$ and $B-1$ mask tokens, forming a block of size $B$. Conditioned on target features in its KV cache, the draft predicts all candidates in one forward pass using \emph{bidirectional attention} within the block. Given the anchor and drafted candidates, the target computes next-token distributions in parallel through a single \emph{causal} forward pass. An acceptance test compares the draft and target outputs, accepting candidates until the first rejection and discarding the remainder. An additional token becomes the next anchor: a correction token at the first rejection, or a bonus token from the target's final next-token prediction if all candidates are accepted. In the $B=5$ example in Fig.~\ref{fig:dflash}, $\mathtt{A}$ and $\mathtt{B}$ are accepted, while $\mathtt{C}$ is replaced by $\mathtt{D}$, yielding $[\mathtt{A},\mathtt{B},\mathtt{D}]$. Target hidden states for the confirmed input prefix $[t,\mathtt{A},\mathtt{B}]$ are fused and injected into the draft KV cache to condition the next block. A block accepting $a$ candidates therefore advances $a+1$ tokens, giving an average acceptance length of $L=1+\mathbb{E}[a]$, with $1\leq L\leq B$.

\subsection{LLM Inference on Edge FPGAs}
\label{subsec:fpga}

Edge FPGAs rely on off-chip memory for LLM weights and KV cache because of limited on-chip capacity~\cite{li2025hummingbird}~\cite{Li2026Hummingbirdplus}. Conventional decoding repeatedly reads weights and the KV cache for each new token and is typically memory bound, whereas prefill permits weight reuse across multiple input tokens. Existing accelerators typically reduce decoding overhead through optimized memory access~\cite{li2025hummingbird} or aggressive weight compression with table-lookup matrix multiplication~\cite{qiao2025tellme}. Supporting prefill and decoding further requires hardware to accommodate their different compute and memory demands within a limited resource budget. PD-Swap~\cite{Zhang2026PDSwap} addresses this by switching attention hardware between prefill and decoding through dynamic partial reconfiguration. Hummingbird+~\cite{Li2026Hummingbirdplus} instead uses multiple token processors to parallelize prefill across tokens and decoding attention across GQA query heads. These designs improve execution within each phase, but decoding still generates tokens sequentially. Speculative decoding introduces parallel candidate verification into generation, allowing target model weights to be reused across multiple candidates. SpecMamba~\cite{Zhong2025specmamba} and SPECTRA~\cite{tombesi2026spectra} optimize FPGA execution for the different workloads of drafting and verification, but they use autoregressive draft models whose token dependencies still limit drafting parallelism. The designs discussed above exploit cross-token weight reuse during prefill or target verification. DFlash makes such reuse possible during drafting as well, motivating a \textbf{unified architecture for prefill, parallel drafting, and target verification} on edge FPGAs.

\begin{figure}[t]
    \centering
    \includegraphics[width=0.98\linewidth]{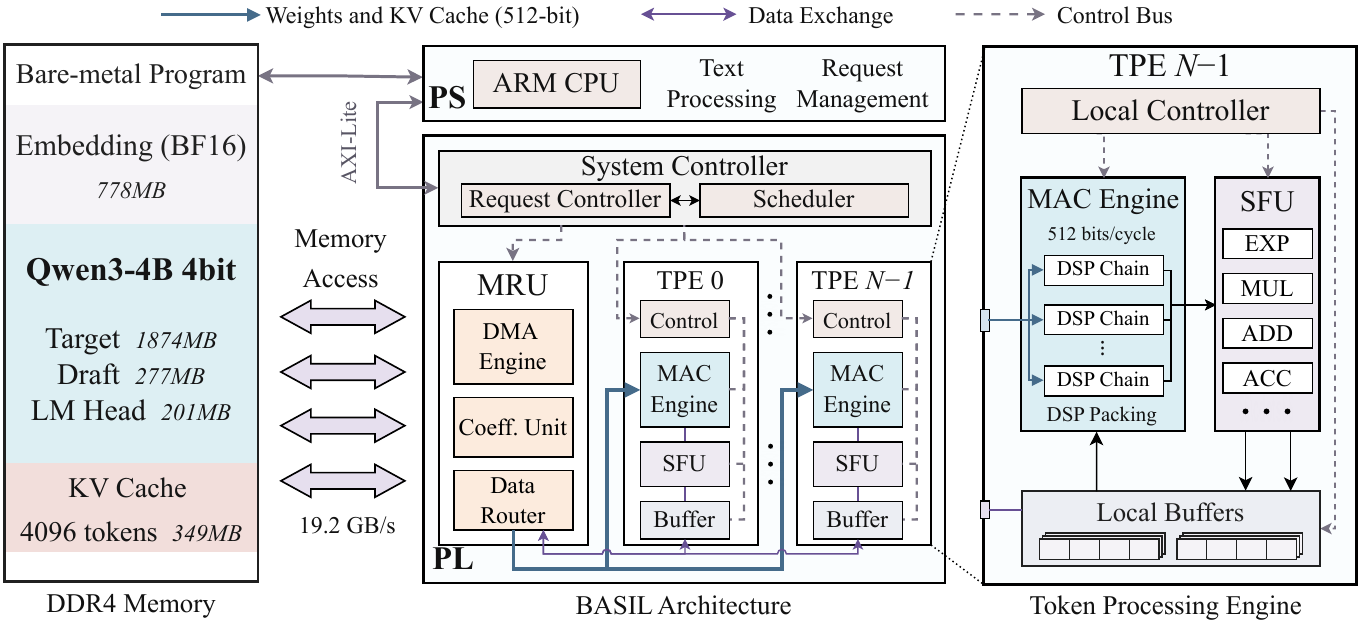}
    \caption{BASIL system architecture overview.}
    \label{fig:basil_overview}
\end{figure}

 \section{BASIL Design Methodology}
 \label{sec:Methodology}

\begin{figure*}[t]
    \centering
    \includegraphics[width=1\linewidth]{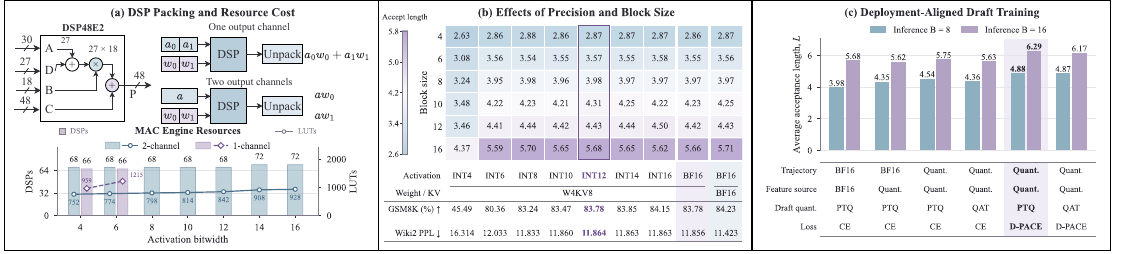}
    \caption{BASIL design exploration: (a) DSP packing and MAC resource cost, (b) precision and block size effects, and (c) deployment-aligned draft training}
    \label{fig:basil_codesign}
\end{figure*}

\subsection{System Overview}
\label{subsec:overview}

Fig.~\ref{fig:basil_overview} shows BASIL, comprising multiple Token Processing Engines (TPEs), a Memory Routing Unit (MRU), and a system controller. The controller schedules model execution. The Arm CPU in the processing system (PS) handles input tokenization, determines the accepted prefix from verification results, and checks stopping conditions. The MRU manages DDR reads and writes and broadcasts weights and KV cache through a 512-bit bus to all TPEs. Each TPE operates on a different token and stores its activations in local buffers. Its MAC engine executes both linear projections and attention, while a special function unit (SFU) handles dequantization, accumulation and nonlinear operations.

This organization exploits intra-block token parallelism in drafting and verification. With $N$ physical TPEs and $B\leq N$, each stage streams its respective model weights once for the entire block. After verification, target features from the confirmed input prefix are used to update the draft KV cache. Prefill partitions the input into chunks of at most $N$ tokens, using the same TPEs for the target forward pass and draft KV injection. The three stages thus share arithmetic resources and data paths, while additional TPEs increase token parallelism without duplicating weight transfers.

To balance memory footprint and model quality, we deploy Qwen3-4B~\cite{qwen3technicalreport} with a five-layer draft model using 4-bit linear-layer weights and an 8-bit KV cache. Embeddings remain in BF16, and the maximum sequence length is set to 4096 tokens. At $300\,\mathrm{MHz}$, the 512-bit broadcast bus supports a peak rate of $19.2\,\mathrm{GB/s}$, matching the KV260's peak DDR bandwidth. To consume one full operand beat per cycle, each TPE's MAC engine is sized for
\begin{equation}
r_{\mathrm{W4}}=\frac{512}{4}=128,\quad r_{\mathrm{KV8}}=\frac{512}{8}=64 \ [\mathrm{MACs/cycle}].
\label{eq:basil_supply_rate}
\end{equation}
These rates correspond to linear projections with 4-bit weights and attention with 8-bit KV operands, respectively.

\subsection{Matching Speculation to Hardware Parallelism}
\label{subsec:DSE}

Under the throughput requirement in~\eqref{eq:basil_supply_rate}, BASIL selects activation precision by balancing implementation cost against model quality and average acceptance length. We then evaluate speculative block sizes for the resulting TPE configurations.

DSP blocks are the primary dedicated arithmetic resources on FPGAs. DSP packing~\cite{Sommer2022dsppacking} enables the DSP48E2's $27\times18$-bit multiplier to compute multiple low-precision products. For example, $a(w_0+2^s w_1)=aw_0+2^saw_1$ shares activation $a$ across two output channels, with bit spacing $s$ and sign correction separating the results. Fig.~\ref{fig:basil_codesign}(a) reports MAC engine synthesis results. Packing across two output channels exhibits \textit{stepwise DSP cost}, requiring 68 DSPs for INT4--INT12 and 72 for INT14--INT16 due to wider $QK^{\mathsf T}$ computation. The evaluated alternative with one output channel saves DSPs at higher LUT cost. The SFU's main arithmetic operations use BF16/FP32 at fixed throughput, making their resource cost largely independent of activation precision.

We use a draft model trained on 200k samples with a training block size of 16 as in DFlash~\cite{chen2026dflash}. With W4KV8 fixed, we sweep activation precision and inference block sizes up to 16, measuring WikiText-2 perplexity~\cite{merity2016wiki} and GSM8K~\cite{cobbe2021gsm8k} accuracy and average acceptance length. Fig.~\ref{fig:basil_codesign}(b) shows lower accuracy and average acceptance length for INT4, while INT12 closely matches the floating-point reference.  BASIL therefore selects \textbf{W4A12KV8}, as INT12 provides the highest tested activation precision in the 68-DSP MAC tier.

With the numerical format fixed, we evaluate whether gains in average acceptance length from larger speculative blocks outweigh increases in execution latency. We treat weight and historical KV cache transfer time as the dominant latency component~\cite{pope2023efficiently}. For $B\leq N$, the TPEs share these transfers across the block. For $B>N$, the block requires $\lceil B/N\rceil$ execution groups of at most $N$ tokens, and we approximate the total read volume by repeating these transfers for each group. At a fixed context length $C$, the estimated execution latency and decoding throughput are

\begin{equation}
\begin{aligned}
\tau(B,N)
&\approx \left\lceil\frac{B}{N}\right\rceil
\frac{W_{\mathrm{D+T}}+K_{\mathrm{D+T}}(C)}{\beta_{\mathrm{eff}}}
+\tau_0,\\
\widehat{S}(B,N)
&=\frac{L(B)}{\tau(B,N)}.
\end{aligned}
\label{eq:basil_round_latency}
\end{equation}
Here, $W_{\mathrm{D+T}}$ and $K_{\mathrm{D+T}}(C)$ denote total weight and historical KV cache read volumes for drafting and verification per execution group. $\beta_{\mathrm{eff}}$ denotes effective DDR bandwidth and $L(B)$ is average acceptance length. $\tau_0$ models the overhead of new KV writes, context updates, and PS interaction as constant.

Fig.~\ref{fig:basil_codesign}(b) shows that $L(B)$ increases with $B$, while $L(B)/B$ decreases. For $B\leq N$, these acceptance gains require no additional weight or historical KV cache reads, whereas $B>N$ introduces repeated reads across execution groups. When the transfer time dominates $\tau_0$, the throughput ratio simplifies to

\begin{equation}
    \frac{\widehat{S}(N,N)}{\widehat{S}(16,N)}
    \approx
    \left\lceil\frac{16}{N}\right\rceil
    \frac{L(N)}{L(16)}.
    \label{eq:basil_block_choice}
\end{equation}
With INT12 activations, $B=N$ yields $2.02\times$ and $1.40\times$ the predicted throughput of $B=16$ for $N=4$ and $N=8$, respectively. BASIL therefore adopts \textbf{$B=\min(N,16)$}. With the microarchitecture optimizations in Section~\ref{sec:microarchitecture}, we implement 8 TPEs on KV260 and configure ZCU102 with 16 TPEs to support the maximum speculative block size considered in this work.

\begin{figure*}[t]
    \centering
    \includegraphics[width=1\linewidth]{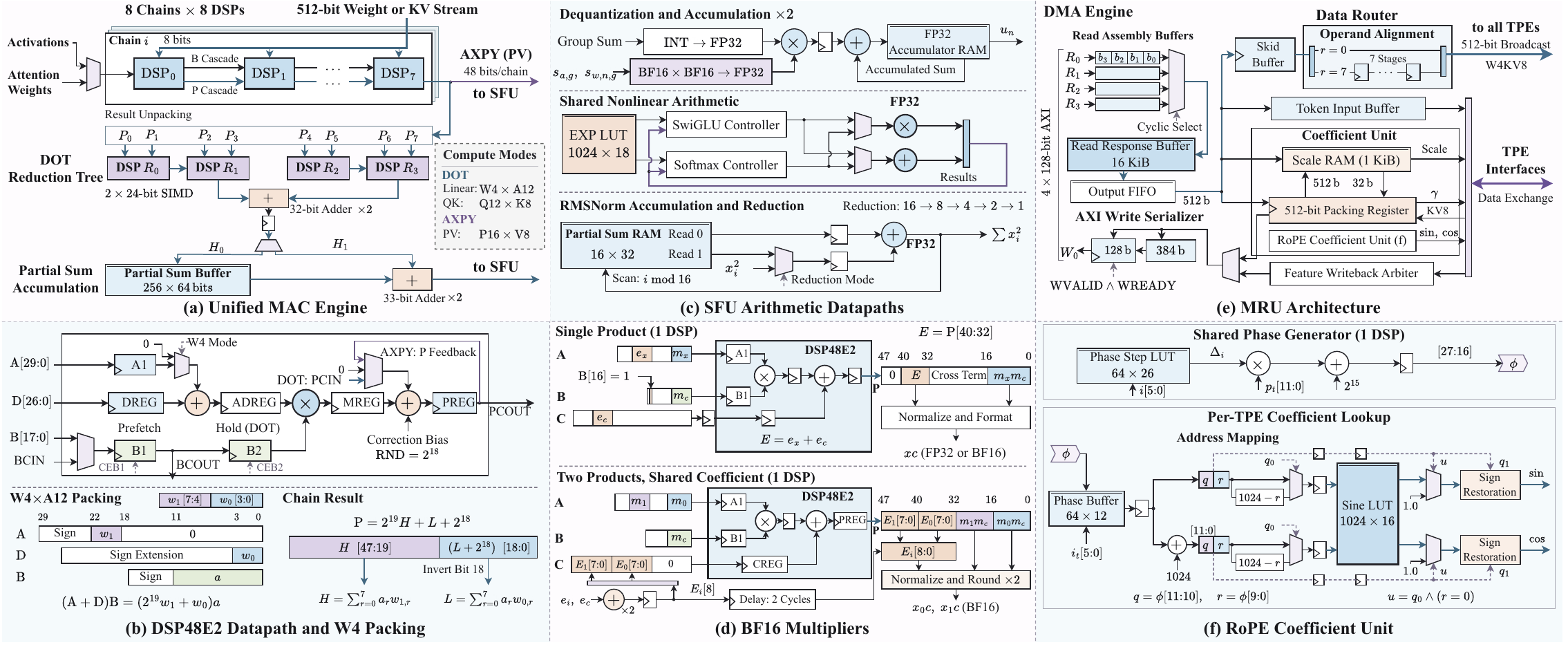}
    \caption{Microarchitecture of the TPE and MRU.}
    \label{fig:basil_microarchitecture}
\end{figure*}

\subsection{Deployment-Aligned Draft Training}
\label{subsec:training}

We regenerate training trajectories and extract conditioning features using the W4A12KV8 target to account for quantization-induced changes in the target's output distributions and features~\cite{kim2026quantdlash}. Fig.~\ref{fig:basil_codesign}(c) compares drafts trained from scratch on 200k samples with a training block size of 16, all evaluated with W4A12KV8 quantization. With DFlash's cross-entropy (CE) loss~\cite{chen2026dflash} and GPTQ-based post-training quantization (PTQ)~\cite{frantar2022gptq} fixed, aligning both trajectories and features achieves higher average acceptance length than aligning features alone, reaching 4.54 at $B=8$ and 5.75 at $B=16$ on GSM8K.

To further increase average acceptance length, we replace DFlash's fixed exponential position weighting with D-PACE~\cite{wu2026dpace}, which adapts loss weights to emphasize positions that limit prefix acceptance. We also compare PTQ with an LSQ-based quantization-aware training (QAT) variant~\cite{esser2020LSQ} for draft weights. D-PACE with PTQ achieves the highest average acceptance length at both inference block sizes. Together with the aligned trajectories and features, this configuration improves average acceptance length by \textbf{22.8\%} at $B=8$ and \textbf{10.7\%} at $B=16$ over the CE+PTQ baseline trained with BF16 target trajectories and features. We train the final draft on the full dataset with this configuration and deploy it at both platforms' inference block sizes.

\section{Microarchitecture and Dataflow}
\label{sec:microarchitecture}

In this section, we present the microarchitecture optimizations and dataflow scheduling of BASIL. We focus on resource sharing and computation overlap to support token parallelism within the FPGA resource budget.

\subsection{Hardware Microarchitecture}
\label{subsec:tpe_microarchitecture}

\subsubsection{\textbf{Unified MAC Engine}}

Each TPE contains a unified MAC engine shown in Fig.~\ref{fig:basil_microarchitecture}(a). The engine operates in DOT mode for linear projections and $QK^{\mathsf T}$ and in AXPY mode for the probability--value product ($PV$)~\cite{li2025hummingbird}. Both modes share eight chains of eight DSP48E2 slices. The DOT output path includes a reduction tree with four additional DSPs in \texttt{TWO24} mode and a partial sum buffer. Each DSP receives 8 bits of the 512-bit broadcast stream. Local operands enter the first DSP of each chain and propagate along the \texttt{B} cascade. In DOT mode, the DSPs hold the activation or query elements and accumulate products along the \texttt{P} cascade. For linear projections, each 48-bit chain output is unpacked into two channel sums. The reduction tree then sums the unpacked results independently for each output channel. The two 64-element reductions for a 128-element group are scheduled apart, so the engine buffers $H_0$ until $H_1$ arrives and forwards their sum to the SFU. In AXPY mode, each DSP accumulates one component of $PV$ in its local \texttt{P} register. Once accumulation is complete, the results are shifted along the \texttt{P} cascade to the chain outputs and sent directly to the SFU.

Fig.~\ref{fig:basil_microarchitecture}(b) details the DSP48E2 datapath. Independent clock enables \texttt{CEB1} and \texttt{CEB2} allow \texttt{B1} to prefetch the next operand while \texttt{B2} holds the current operand during DOT computation. For linear projections, the 4-bit weights $w_1$ and $w_0$ occupy \texttt{A[22:19]} and \texttt{D[3:0]}, respectively, and the 12-bit activation $a$ occupies \texttt{B[11:0]}. All operands are sign-extended, with \texttt{A[18:0]} set to zero. The pre-adder and multiplier compute $(2^{19}w_1+w_0)a$, producing two packed products per cycle. At the end of each chain, the final DSP adds the \texttt{RND} constant $2^{18}$ to give $\mathtt{P}=2^{19}H+L+2^{18}$, where $H$ and $L$ are the two channel sums. Since $0\leq L+2^{18}<2^{19}$, \texttt{P[47:19]} gives $H$ directly, and inverting bit~18 of \texttt{P[18:0]} recovers $L$. For $QK^{\mathsf T}$ and $PV$, \texttt{INMODE} gates off the pre-adder's \texttt{A} input. The \texttt{D} port receives an 8-bit key or value element, paired at the \texttt{B} port with a 12-bit query element or a 16-bit attention weight, respectively. For accumulation, \texttt{OPMODE} selects \texttt{PCIN} in DOT mode and local \texttt{P} feedback in AXPY mode. Both modes thus share the same DSP chains.

\begin{figure}[t]
    \centering
    \includegraphics[width=0.98\linewidth]{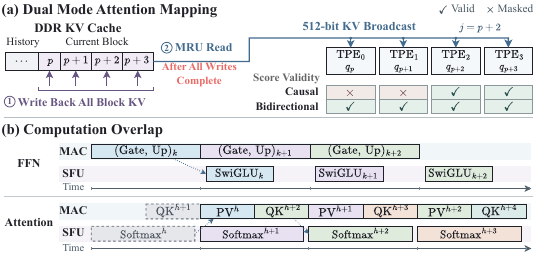}
    \caption{Dual mode attention mapping and computation scheduling in BASIL.}
    \label{fig:dataflow}
\end{figure}

\subsubsection{\textbf{Special Function Unit}}

The SFU provides two parallel dequantization and accumulation paths to match the MAC engine's two output channels, as shown in Fig.~\ref{fig:basil_microarchitecture}(c). Each path converts an integer group sum $D_{n,g}$ to FP32 and updates the channel accumulator as $u_n\leftarrow u_n+D_{n,g}(s_{a,g}s_{w,n,g})$, using BF16 activation and weight scales $s_{a,g}$ and $s_{w,n,g}$. Softmax and SwiGLU execute in the attention and FFN stages, respectively, and therefore share an FP32 multiplier, an FP32 adder, and an exponential lookup table. For RMSNorm, accumulation of $x_i^2$ is interleaved across 16 partial sums indexed by $i\bmod16$ to hide the adder feedback latency. The same adder subsequently reduces these partial sums to $\sum_i x_i^2$.

FP32 addition and multiplication employ the Xilinx Floating-Point Operator IP. The BF16 multipliers in Fig.~\ref{fig:basil_microarchitecture}(d) exploit operand packing to implement each unit with one DSP48E2. Here, $m$ denotes an 8-bit significand including the implicit leading bit, and $e$ an 8-bit biased exponent. The single product unit computes $m_xm_c$ and $E=e_x+e_c$ within the DSP to produce the FP32 scale product $s_{a,g}s_{w,n,g}$. For RoPE computation, the dual product unit packs $m_0$ and $m_1$ with 16-bit spacing and multiplies both by the shared coefficient significand $m_c$. The two 16-bit products are normalized and rounded to BF16, yielding $x_0c$ and $x_1c$ per cycle.

\subsubsection{\textbf{Memory Routing Unit}}

To improve DDR bandwidth utilization and control resource overhead, we implement a custom DMA backend for the MRU, as shown in Fig.~\ref{fig:basil_microarchitecture}(e). The DMA distributes successive 2~KiB address segments across four 128-bit AXI ports. Each port issues read bursts independently and supports multiple outstanding read transactions. On each port, a read assembly buffer assembles four consecutive 128-bit data beats into a 512-bit word. The shared read response buffer forwards the assembled words to the data router for operand alignment and broadcast, supporting one 512-bit word per cycle to all TPEs. For writeback, the MRU serializes each 512-bit word into four 128-bit beats on the write channel of AXI port~0. For RoPE coefficient generation, the MRU combines a shared phase generator with parallel lookup paths, as shown in Fig.~\ref{fig:basil_microarchitecture}(f). One DSP computes 12-bit phases $\phi$ from token position $p_t$ and phase step $\Delta_i$ for dimension pair $i$. These phases are cached in per-TPE phase buffers for reuse across heads. Each lookup path receives the index $i_t$ from its corresponding TPE and supplies a BF16 sine/cosine pair per cycle using a sine LUT implemented in one dual-port RAMB18.

\subsection{Dataflow Scheduling}
\label{subsec:dataflow_scheduling}

\subsubsection{\textbf{Dual Mode Attention Mapping}}

Parallel drafting in DFlash requires \emph{bidirectional attention} within the block, whereas target verification and prefill require \emph{causal attention}. BASIL maps both modes onto a unified dataflow with KV broadcast and local attention masking, as shown in Fig.~\ref{fig:dataflow}(a). The MRU begins reading the KV cache after all keys and values for the current block have been written back to DDR. For each query head, the MRU reads the corresponding keys and values position by position across the prefix and current block and broadcasts them to all TPEs. For a block starting at $p$, TPE~$t$ holds query $q_{p+t}$. Bidirectional mode treats all broadcast positions as valid, whereas causal mode masks positions $j>p+t$ and sets their attention probabilities to zero.

\subsubsection{\textbf{Computation Overlap}}

BASIL overlaps MAC engine and SFU computation across FFN tiles and attention heads to reduce MAC engine stalls, as shown in Fig.~\ref{fig:dataflow}(b). In the FFN, we reorder the gate and up projection weights to pair corresponding output channels within each tile. While the MAC engine computes the projections for tile $k+1$, the SFU reads the paired outputs of tile $k$ from a FIFO and applies $\mathrm{SwiGLU}_k$. For attention, two row buffers hold intermediate results for different heads. In steady state, the SFU applies $\mathrm{Softmax}^{h+1}$ to scores stored in one buffer, while the MAC engine reads probabilities from the other for $\mathrm{PV}^{h}$ and then reuses that buffer to store the scores from $\mathrm{QK}^{h+2}$. $QK$ and $PV$ read equal amounts of INT8 key and value data, respectively, and have comparable execution latency at the same effective bandwidth. Their consecutive execution provides an overlap window for Softmax.

\section{Evaluation And Results}
\label{sec:evaluation}

\subsection{Experiment Setup}
\label{subsec:setup}

\subsubsection{\textbf{Hardware}}

\begin{figure}[t]
    \centering
    \includegraphics[width=0.98\linewidth]{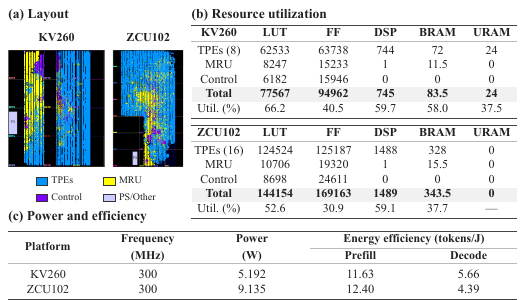}
    \caption{Implementation results on KV260 and ZCU102. The \textit{Other} category is included in the totals but omitted from the resource utilization table.}
    \label{fig:ppa}
\end{figure}

We implement BASIL in SpinalHDL~\cite{spinalhdl} and perform functional simulation using Verilator~\cite{verilator}. The design is synthesized and implemented using Vivado~2025.1 at 300~MHz. We implement 8 TPEs on KV260 and 16 TPEs on ZCU102, with the KV260 implementation occupying approximately $97\%$ of its CLBs. The KV260 provides 4~GB of 64-bit PS DDR4 at 2400~MT/s. On ZCU102, we increase the PS DDR4 data rate from 2133 to 2400~MT/s by modifying the DDR clock configuration in the boot firmware. Both platforms thus provide peak DDR bandwidth of 19.2~GB/s. Fig.~\ref{fig:ppa} shows the implementation results and routed layouts. Resource utilization and power estimates are obtained from Vivado reports.

\subsubsection{\textbf{Model and Data}}

We train the final draft using the configuration selected in Section~\ref{subsec:training} on approximately 1.4M trajectories regenerated from Open-PerfectBlend~\cite{openperfectblend}.  Training runs for six epochs on $8\times$ A100 GPUs using SpecForge~\cite{specforge2025}, with SGLang~\cite{Zheng2024sglang} serving and Mooncake Transfer Engine~\cite{qin2025mooncake} supporting online feature capture to reduce storage overhead. We use symmetric W4A12KV8 quantization with group size 128. Activations and KV cache are dynamically quantized, and deployed weights are quantized using GPTQ~\cite{frantar2022gptq}. GPU-based model quality and acceptance evaluations use INT4 weights and fake quantization for activations and KV cache.

\subsubsection{\textbf{Evaluation}}
We evaluate end-to-end inference on FPGA and Jetson Orin Nano with one request at a time, recording prefill and decode latency within each run. Overall throughput for each phase is computed from its aggregate token count and execution time across all requests. All generation tests use greedy decoding.

\begin{table}[t]
    \centering
    \begin{threeparttable}
    \caption{Model quality and average acceptance length.}
    \label{tab:model_results}
    \fontsize{7.5}{9}\selectfont

    \setlength{\tabcolsep}{2.5pt}
    \setlength{\aboverulesep}{0.35ex}
    \setlength{\belowrulesep}{0.35ex}

    \begin{tabular}{@{\hspace{6pt}}lrr@{\hspace{10pt}}lrr@{\hspace{6pt}}}
    \toprule
    \multicolumn{6}{c}{Target model quality (\%)} \\
    \cmidrule(lr){1-6}
    Task & BF16 & Deployed & Task & BF16 & Deployed \\
    \midrule
    MMLU~\cite{hendrycks202mmlu}      & 70.10 & 68.07 & IFEval~\cite{zhou2023ifeval}    & 79.11 & 78.56 \\
    HellaSwag~\cite{zellers2019hellaswag} & 69.95 & 68.17 & GSM8K~\cite{cobbe2021gsm8k}     & 84.23 & 83.78 \\
    ARC-C~\cite{clark2018arc}     & 62.63 & 59.39 & HumanEval~\cite{chen2021codex} & 82.32 & 79.27 \\
    \midrule
    \multicolumn{6}{c}{average acceptance length $L$} \\
    \cmidrule(lr){1-6}
    Task & $B=8$ & $B=16$ & Task & $B=8$ & $B=16$ \\
    \midrule
    GSM8K~\cite{cobbe2021gsm8k}   & 5.45 & 7.24 & HumanEval~\cite{chen2021codex}     & 5.85 & 8.59 \\
    MATH500~\cite{lightman2024math} & 6.19 & 8.84 & MBPP~\cite{austin2021mbpp}          & 5.86 & 7.46 \\
    AIME24~\cite{maa_aime}  & 4.96 & 6.12 & MT-Bench~\cite{Zheng2023MTBENCH}      & 3.61 & 3.83 \\
    AIME25~\cite{maa_aime}  & 4.90 & 6.48 & LiveCodeBench~\cite{jain2025LCB} & 5.86 & 8.31 \\
    \bottomrule
    \end{tabular}

    \begin{tablenotes}[flushleft]
    \footnotesize
    \raggedright
    \item[] Deployed denotes W4A12KV8, used for all acceptance measurements. All evaluations use non-thinking mode.
    \end{tablenotes}
    \end{threeparttable}
\end{table}

\begin{table*}[t]
    \centering
    \begin{threeparttable}
    \caption{Prefill and decode performance on GPU SoCs and representative FPGA accelerators.}
    \label{tab:basil-comparison}
    \fontsize{7.5}{9}\selectfont

    \setlength{\tabcolsep}{6.7pt}
    \setlength{\aboverulesep}{0.35ex}
    \setlength{\belowrulesep}{0.35ex}
    \newcommand{\bhead}[2]{\begin{tabular}[c]{@{}l@{}}#1\\#2\end{tabular}}
    \newcommand{\bmid}[1]{\multirow{2}{*}[-0.25ex]{#1}}
    \newcommand{\bsd}{\textsuperscript{SD}}

    \begin{tabular}{@{\hspace{6pt}}lllrrlcrrrrr@{\hspace{6pt}}}
    \toprule
    \multicolumn{2}{c}{Implementation} & \multicolumn{3}{c}{Hardware} & \multicolumn{2}{c}{Target model} & \multicolumn{2}{c}{Throughput} & \multicolumn{2}{c}{Energy efficiency} & \multicolumn{1}{c@{\hspace{6pt}}}{Weight-equiv.} \\
    \cmidrule(lr){1-2}\cmidrule(lr){3-5}\cmidrule(lr){6-7}\cmidrule(lr){8-9}\cmidrule(lr){10-11}\cmidrule(lr){12-12}
    \bmid{Class} & \bmid{System} & \bmid{Device} & BW & Power & \bmid{Model} & Precision & \multicolumn{2}{c}{tokens/s} & \multicolumn{2}{c}{tokens/J} & BW ratio \\
    \cmidrule(lr){7-7}\cmidrule(lr){8-9}\cmidrule(lr){10-11}
     & & & GB/s & W & & W/A/KV & Prefill & Decode & Prefill & Decode & $R_W$ ($\times$) \\
    \midrule
    \multirow{2}{*}{\bhead{GPU}{SoC}} & Target only & Orin Nano & 102 & 20.51 & Qwen3-4B & 4/16/16 & 919.74 & 14.98 & 44.84 & 0.73 & 0.3 \\
     & +DFlash\bsd & Orin Nano & 102 & 20.89 & Qwen3-4B & 4/16/16 & 781.72 & 68.92 & 37.42 & 3.3 & 1.4 \\
    \midrule
    \multirow{2}{*}{\bhead{HBM}{FPGA}} & FlightLLM~\cite{Zeng2024FlightLLM} & U280 & 460 & 45 & Llama-2-7B & 3.5/8$^{s}$ & -- & 55 & -- & 1.22 & 0.35 \\
     & EdgeLLM~\cite{Huang2025edgellm} & VCU128 & 460 & 56.8 & ChatGLM2-6B & 4/16$^{s}$ & -- & 85.8 & -- & 1.51 & 0.32 \\
    \midrule
    \multirow{8}{*}{\bhead{DDR}{FPGA}} & LightMamba~\cite{Wei2025LightMamba} & VCK190 & 12 & 3.2 & Mamba2-2.7B & 4/4 & -- & 7.21 & -- & 2.25 & 0.78 \\
     & SpecMamba\bsd~\cite{Zhong2025specmamba} & VCK190 & 12 & -- & Mamba2-2.7B & 4/4 & -- & 20.6 & -- & -- & 2.68 \\
     & SPECTRA\bsd~\cite{tombesi2026spectra} & XCVU19P & 45 & 19.9 & GPT-2 774M & 32 & -- & 0.69 & -- & 0.03 & 0.05 \\
     & Hummingbird~\cite{li2025hummingbird} & KV260 & 19.2 & 3.81 & Llama-3-8B & 4/24/8 & -- & 4.8 & -- & 1.26 & 0.9 \\
     & Hummingbird+~\cite{Li2026Hummingbirdplus} & ZU3EG & 34 & 7.33 & Qwen3-30B-A3B & 4/12/8 & 50 & 18 & 6.82 & 2.46 & 0.79 \\
     & TeLLMe~\cite{qiao2025tellme} & KV260 & 17.1 & 4.8 & BitNet 0.73B & 1.58/8 & 143 & 25 & 29.79 & 5.21 & 0.33 \\
    \cmidrule(l){2-12}
     & \textbf{BASIL (8-TPE)}\bsd & KV260 & 19.2 & 5.19 & Qwen3-4B & 4/12/8 & \textbf{60.4} & \textbf{29.4} & 11.63 & 5.66 & \textbf{3.18} \\
     & \textbf{BASIL (16-TPE)}\bsd & ZCU102 & 19.2 & 9.14 & Qwen3-4B & 4/12/8 & \textbf{113.3} & \textbf{40.1} & 12.4 & 4.39 & \textbf{4.33} \\
    \bottomrule
    \end{tabular}

    \begin{tablenotes}[flushleft]
    \footnotesize
    \raggedright
    \item[] \bsd\,Speculative decoding (DFlash for BASIL). $^{s}$\,Sparse weights. W/A/KV denotes weight, activation, and KV cache precision in bits. Data for prior works are taken from papers or public code repositories, with some values derived from reported results. (--) indicates unavailable data or decode-only acceleration.
    \end{tablenotes}
    \end{threeparttable}
\end{table*}

\subsection{Model Quality and Acceptance}
\label{subsec:quality}

Table~\ref{tab:model_results} reports GPU evaluations of target model quality and average acceptance length on widely used benchmarks. The original BF16 target model without quantization serves as the reference. The deployed W4A12KV8 model shows an acceptable loss in model quality across the evaluated tasks while substantially reducing memory requirements. The draft trained on the full dataset achieves average acceptance lengths of $3.61$--$6.19$ at $B=8$ and $3.83$--$8.84$ at $B=16$. The lower acceptance lengths on MT-Bench are consistent with its high entropy dialogue setting. On GSM8K, average acceptance length improves over the 200k-sample results in Fig.~\ref{fig:basil_codesign}(c), reaching $5.45$ and $7.24$ at $B=8$ and $B=16$, respectively, and increasing the number of output tokens per speculative block.

\begin{figure}[t]
    \centering
    \includegraphics[width=0.98\linewidth]{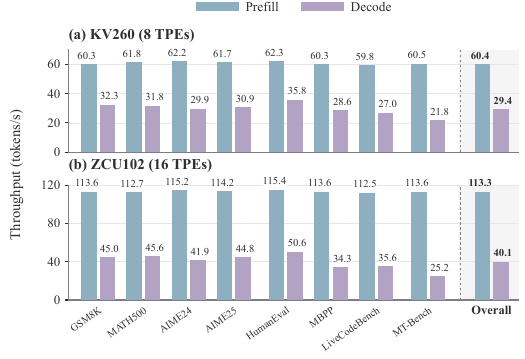}
    \caption{End-to-end prefill and decode throughput across benchmarks.}
    \label{fig:throughput}
\end{figure}

\begin{figure}[t]
    \centering
    \includegraphics[width=0.95\linewidth]{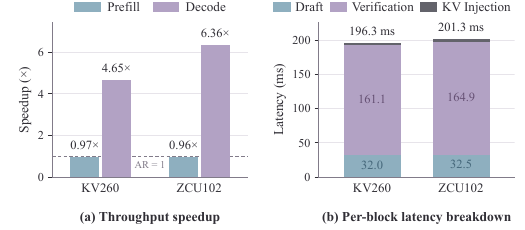}
    \caption{Measured performance: (a) speedup over the simulated autoregressive baseline (AR) and (b) average latency breakdown per speculative block.}
    \label{fig:analysis}
\end{figure}

\subsection{Inference Performance and Execution Analysis}
\label{subsec:performance}

Fig.~\ref{fig:throughput} reports measured FPGA throughput across multiple benchmarks in Section~\ref{subsec:quality}. At the same peak DDR bandwidth of $19.2$~GB/s, the KV260 and ZCU102 implementations achieve overall prefill throughputs of $60.4$ and $113.3$~tokens/s and decoding throughputs of $29.4$ and $40.1$~tokens/s, respectively. Prefill throughput varies little across tasks, while differences in average acceptance length reported in Table~\ref{tab:model_results} contribute to the larger variation in decoding throughput.

We further implement a cycle-accurate simulation model for target-only inference. Fig.~\ref{fig:analysis}(a) shows BASIL's decoding speedups of $\mathbf{4.65\times}$ on KV260 and $\mathbf{6.36\times}$  on ZCU102 over the simulated baselines. KV injection causes only a small reduction in prefill throughput, which remains at $0.97\times$ and $0.96\times$ that of the corresponding baselines.

We measure execution latency using accelerator performance counters and DDR read volume using the PS DDR AXI Performance Monitor (APM). Between the $B=N=8$ and $B=N=16$ configurations, average DDR read volume per block remains nearly unchanged at $3.031$ and $3.008$~GB, respectively. Average execution latency increases by only $2.5\%$, from $196.3$ to $201.3$~ms, as shown in Fig.~\ref{fig:analysis}(b). Sharing weight and historical KV cache reads across TPEs enables both implementations to process their speculative blocks with comparable DDR read volumes and execution latencies.

\subsection{Cross-Platform Comparison}
\label{subsec:compare}

Table~\ref{tab:basil-comparison} compares BASIL with Jetson Orin Nano and representative FPGA accelerators. With peak DDR bandwidth of $19.2$~GB/s, BASIL achieves the highest decoding throughput among the listed DDR FPGA systems. Notably, SpecMamba and SPECTRA also employ speculative decoding for Mamba2-2.7B and GPT-2 774M, respectively, but still rely on autoregressive drafting. BASIL achieves higher decoding throughput on the larger Qwen3-4B target while unifying prefill, parallel drafting, and target verification on multiple TPEs.

To compare systems across models and bandwidths, we define the weight-equivalent bandwidth ratio as $R_W=S_{\mathrm{dec}}W_{\mathrm{AR}}/\beta_{\mathrm{peak}}$, where $S_{\mathrm{dec}}$ is decoding throughput, $W_{\mathrm{AR}}$ is off-chip target weight traffic per autoregressive step, and $\beta_{\mathrm{peak}}$ is peak memory bandwidth. BASIL's measured decoding throughput reaches $3.18\times$ and $4.33\times$ the weight-only autoregressive throughput bound in Fig.~\ref{fig:fig1_bandwidth} on KV260 and ZCU102, respectively.

We also evaluate Qwen3-4B on Jetson Orin Nano using vLLM with INT4 weights and BF16 activations and KV cache, as the Orin backend lacks optimized kernels for A12 activations and the KV8 cache. We regenerate trajectories with this target, train a separate draft from scratch on the full dataset using the same training configuration as for BASIL, and run DFlash with $B=16$. With DFlash enabled on all three platforms, BASIL achieves $1.72\times$ and $1.33\times$ Orin's decoding energy efficiency on KV260 and ZCU102, with only $18.8\%$ of Orin's peak memory bandwidth.

\section{conclusion}
\label{sec:conclusion}

We present BASIL, an algorithm--hardware co-designed system with a unified architecture for prefill, parallel drafting and verification. Matching block size to on-chip token parallelism enables cross-token weight reuse, while deployment-aligned draft training increases average acceptance length. At a peak DDR bandwidth of $19.2$~GB/s, BASIL achieves Qwen3-4B decoding throughputs of $29.4$ and $40.1$~tokens/s on KV260 and ZCU102, reaching up to $4.33\times$ the weight-only autoregressive throughput bound.

\bibliographystyle{IEEEtran}
\bibliography{myIEEE,reference}
\end{document}